\documentclass[aps,twocolumn,nofootinbib,superscriptaddress]{revtex4-1}
\usepackage{amsfonts,bbold}
\usepackage[normalem]{ulem}
\usepackage{amssymb,amsmath}
\usepackage{color}
\usepackage{epsfig}
\usepackage{tikz}

\usetikzlibrary{arrows.meta}

\newcommand{\TypeIIcon}{
\begin{tikzpicture}[scale=0.55, baseline=-0.6ex, >=Latex, line cap=round]
  \draw[->, thick] (0,0) -- (0:1.2);
  \draw[->, thick] (0,0) -- (35:1.2);
  \draw[->, thick] (0,0) -- (75:1.2);
  \draw[->, thick] (0,0) -- (120:1.2);
\end{tikzpicture}
}

\newcommand{\TypeIIIcon}{
\begin{tikzpicture}[scale=0.55, baseline=-0.6ex, >=Latex, line cap=round]
  \draw[->, thick] (-0.04,0) -- ++(90:1.2);
  \draw[->, thick] ( 0.04,0) -- ++(90:1.2);
  \draw[->, thick] (0,0) -- (25:1.2);
  \draw[->, thick] (0,0) -- (0:1.2);
\end{tikzpicture}
}

\newcommand{\TypeDIcon}{
\begin{tikzpicture}[scale=0.55, baseline=-0.6ex, >=Latex, line cap=round]
  \draw[->, thick] (-0.05,0) -- ++(90:1.2);
  \draw[->, thick] ( 0.05,0) -- ++(90:1.2);
  \draw[->, thick] (-0.05,-0.05) -- ++(30:1.35);
  \draw[->, thick] ( 0.05, 0.05) -- ++(30:1.35);
\end{tikzpicture}
}

\newcommand{\TypeIIIIcon}{
\begin{tikzpicture}[scale=0.55, baseline=-0.6ex, >=Latex, line cap=round]
  \draw[->, thick] (-0.08,0) -- ++(90:1.2);
  \draw[->, thick] ( 0.00,0) -- ++(90:1.2);
  \draw[->, thick] ( 0.08,0) -- ++(90:1.2);
  \draw[->, thick] (0,0) -- (25:1.2);
\end{tikzpicture}
}

\newcommand{\TypeNIcon}{
\begin{tikzpicture}[scale=0.55, baseline=-0.6ex, >=Latex, line cap=round]
  \draw[->, thick] (-0.12,0) -- ++(90:1.2);
  \draw[->, thick] (-0.04,0) -- ++(90:1.2);
  \draw[->, thick] ( 0.04,0) -- ++(90:1.2);
  \draw[->, thick] ( 0.12,0) -- ++(90:1.2);
\end{tikzpicture}
}

\newcommand{\TypeOIcon}{
\begin{tikzpicture}[scale=0.55, baseline=-0.6ex, >=Latex, line cap=round]
  \draw[thick] (0,0) circle (0.55);
  \fill (0,0) circle (0.04);
\end{tikzpicture}
}

\newcommand{\Comment}[1]{{}}
\definecolor{MyDarkBlue}{rgb}{0.15,0.15,0.45}
\usepackage[linktocpage=true]{hyperref}
\hypersetup{
colorlinks=true,
citecolor=MyDarkBlue,
linkcolor=MyDarkBlue,
urlcolor=MyDarkBlue,
}
\usepackage{xcolor} 
\newcommand{\be}{\begin{equation}}
\newcommand{\ee}{\end{equation}}
\newcommand{\bea}{\begin{eqnarray}}
\newcommand{\eea}{\end{eqnarray}}

\newcommand{\bnabla}{\bar\nabla}

\begin{document}

\title{No-gos for Kerr-Schild Solutions in Massive Gravity and Bigravity}

\author{Lucas Fernandez-Sarmiento and Rachel A. Rosen}
\affiliation{Department of Physics, Carnegie Mellon University,\\ Pittsburgh, PA 15213, USA}

\begin{abstract} 

We consider the existence of Kerr-Schild type solutions in massive gravity and bigravity.  We show that, under general assumptions, Kerr-Schild solutions in these theories are only compatible with a trace-free stress-energy tensor and thus cannot be used to describe black holes.  We then demonstrate that the equations of motion fix the Kerr-Schild null congruence to be geodesic, with zero expansion, shear or twist, indicating that the spacetime must have Kundt geometry.  We argue that the only allowed non-trivial vacuum solutions must be Petrov type $N$, in agreement with massive gravity and bigravity Kerr-Schild solutions found previously in the literature.

\end{abstract}

\maketitle

\section{Introduction and Summary}
\label{intro}
 \vspace{-.5cm}
In General Relativity, a notable number of exact solutions to Einstein's equations can be written in the Kerr-Schild form \cite{KerrSchild1965}.  Schwarzschild, Kerr, Reissner–Nordstr\"om, and Kerr–Newman black holes all can be written as Kerr-Schild metrics, along with pp-waves and Vaidya spacetimes.  Moreover, Kerr-Schild solutions play a central role in the establishment of the classical double copy (see, e.g., \cite{Monteiro:2014cda}).

Because of this, Kerr-Schild solutions have the potential to be a useful tool in theories of massive gravity as well.  While pp-waves in massive gravity and bigravity have been found in, e.g., \cite{Mohseni:2011vv,Mohseni:2012ug,Camanho:2016opx,Hinterbichler:2017qyt,Bonifacio:2017nnt,Flinckman:2026adv}, physical analytic black hole solutions have posed a much greater challenge. Known solutions possess either coordinate-invariant curvature singularities at the black hole horizon, or are time-dependent and strictly perturbative, or rely on a choice of parameters that renders the massive gravity theory infinitely strongly coupled, as we will discuss further below (see also \cite{Deffayet:2011rh,Mirbabayi:2013sva,Rosen:2017dvn}). Moreover, the massive double copy involving spin-2 particles is just starting to be understood (see, e.g., \cite{Johnson:2020pny,Momeni:2020vvr,Gonzalez:2021bes,Gonzalez:2021ztm,CarrilloGonzalez:2022mxx,Lust:2023sfk}).  A more complete picture of Kerr-Schild solutions in massive gravity is important for determining the existence of black hole solutions, as well as developing the classical massive double copy.

In this work we determine under what conditions Kerr-Schild solutions are possible in massive gravity.\footnote{We note the earlier work \cite{BaccettiMartinMorunoVisser2012} which explores Kerr-Schild type ansatze for massive gravity and bigravity and the implications of the Bianchi identity but does not otherwise enforce the massive gravity equations of motion.}  Our main assumption is that of a well-defined weak field limit in which the non-linear massive gravity theory reduces to that of the linear Fierz-Pauli massive spin-2 particle on a flat background \cite{Fierz:1939ix}. For this work, we take the non-linear dRGT massive gravity theory \cite{deRham:2010kj} with a Minkowski reference metric to be our starting point.  However, we emphasize that this is largely incidental: our results would be the same as if we had taken linear Fierz-Pauli massive gravity as our starting point.  For our purposes, the value of the non-linear dRGT theory is that it reduces to the linear Fierz-Pauli theory on the Kerr-Schild ansatz and thus all the solutions we find for the linear theory are automatically exact solutions of the full non-linear dRGT theory.    

Analyzing the massive gravity equations of motion with the Kerr-Schild form, we find that they are only compatible with a trace-free stress energy tensor, thus ruling out the possibility of black hole solutions of the Kerr-Schild type in massive gravity.  Furthermore, we find that for vacuum solutions, the Kerr-Schild null congruence is geodesic and the optical matrix vanishes, giving zero expansion, shear and twist.  The corresponding spacetime therefore must be of the Kundt class.  Direct calculation shows that non-trivial vacuum solutions must be Petrov type $N$.  We argue that our results must hold for bigravity theories as well.

We note that exact solutions in dRGT massive gravity have been studied extensively under the scenario that the reference metric is rescaled by a constant factor $f_{\mu\nu} = C^2 \eta_{\mu\nu}$, along with an additional auxiliary condition 
that sets to zero the graviton mass.  (See, e.g., \cite{Comelli:2011wq,Tasinato:2013rza,BabichevFabbri2014,Babichev:2015xha} for early work as well as \cite{AyonBeatoHiguitaMendez2016,AyonBeatoEtAl2018,GarciaCompeanRamos2025} for more recent developments.) Specifically, the auxiliary condition eliminates the quadratic non-derivative self-interactions of the spin-2 field while preserving higher order self-interactions.  Because of this, the theory is infinitely strongly coupled with no weak field limit.  This can be seen at the level of the known solutions to this theory as they do not exhibit the expected Yukawa suppression of the potential at large distances from a source.  Here, we consider only $C=1$ and $m \neq 0$ as we want our solutions to have a continuous limit with the linear theory of a massive graviton on flat background, i.e., with the original Fierz-Pauli theory.

\section{Kerr-Schild in Massive Gravity}
 \vspace{-.5cm}
We take our non-linear theory to be the ghost-free massive gravity theory of de Rham, Gabadadze and Tolley \cite{deRham:2010kj} with a dynamical metric $g_{\mu\nu}$ and a non-dynamical reference metric $f_{\mu\nu}$:  
\be
\label{L}
{\cal L} = \frac{M_{P}^2}{2}\sqrt{-g}\left[R[g]-2 m^2\sum_{n=0}^4 \beta_n S_n(\sqrt{g^{-1} f}) \right] \, .
\ee
The $S_n$ are the $n$-th elementary symmetric polynomials of the eigenvalues of the matrix square root of $g^{\mu\lambda}f_{\lambda\nu}$.  They are given by
\bea
\label{potential}
\begin{array}{l}
S_0 (\mathbb{X})= 1  \, ,  \vspace{.1cm} \\
S_1(\mathbb{X})= [\mathbb{X}]  \, ,  \vspace{.1cm} \\
S_2(\mathbb{X})= \tfrac{1}{2}([\mathbb{X}]^2-[\mathbb{X}^2]) \, ,  \vspace{.1cm} \\
S_3(\mathbb{X})= \tfrac{1}{6}([\mathbb{X}]^3-3[\mathbb{X}][\mathbb{X}^2]+2[\mathbb{X}^3]) \, ,  \vspace{.1cm} \\
S_4(\mathbb{X})=\det \mathbb X\, ,
\end{array}
\eea
where the square brackets denote the trace of the enclosed matrix.   This form of the potential guarantees that the classical theory propagates only the correct five degrees of freedom of the massive graviton \cite{Hassan:2011hr,Hassan:2011tf} and no additional Boulware-Deser ghost \cite{Boulware:1973my}.

The $\beta_n$ are free constant coefficients subject to two constraints.  The requirement of no tadpoles when expanding $g_{\mu\nu}$ about $f_{\mu\nu}$ fixes
\be
\label{cc}
\beta_0 + 3 \beta_1 + 3 \beta_2 + \beta_3 = 0 \, ,
\ee
while the correct normalization of the Fierz-Pauli mass $m$ when expanding $g_{\mu\nu}$ about $f_{\mu\nu}$ fixes
\be
\label{mass}
\beta_1 +2\beta_2 +\beta_3 =1 \, .
\ee
In addition, $\beta_4$ multiplies a term which is non-dynamical and doesn't contribute to the equations of motion.  Thus, of the five $\beta_n$ there are two independent parameters, in addition to the Planck mass $M_P$ and the graviton mass $m$. They parametrize the higher order self-interactions, away from the free theory.

The goal of this work is to investigate the conditions under which this theory admits solutions of the Kerr-Schild form:
\be
\label{KS}
g_{\mu\nu} = f_{\mu\nu} +F(x) k_\mu k_\nu \, ,
\ee\\
where $k^\mu$ is a null vector $k^\mu k_\mu = 0$.

With this form, the matrix square root takes an especially simple form
\be
(\sqrt{g^{-1}f})^\mu_{~\nu} = \delta^\mu_{~\nu} -\frac{1}{2}F(x)k^\mu k_\nu \, .
\ee
As a result, the mass term in the equations of motion linearizes and the full, non-perturbative equations of motion become
\be
\label{EOM}
G_{\mu\nu} +\frac{1}{2}m^2 F(x) k_\mu k_\nu = 8 \pi G T_{\mu\nu} \, ,
\ee
where we have assumed that the massive spin-2 field is canonically coupled to a source.  Significantly, all of the free coefficients $\beta_n$ have dropped out of this expression. The mass term is the same as if we had started from the linear Fierz-Pauli theory.

We note that the mass term acts like a null fluid coupled to General Relativity, i.e.,  we could mimic its effect with an additional stress tensor
\be
T_{\mu\nu}^{(m)} = -\frac{m^2}{16 \pi G} F(x) k_\mu k_\nu \, .
\ee
However, unlike an ordinary null fluid, its density is fixed by the strength of the metric perturbation itself $F(x)$.

\section{Bianchi Identity}
 \vspace{-.5cm}
We assume that the stress tensor is covariantly conserved $\nabla_\mu T^{\mu\nu} = 0$.  The Bianchi identity on the Einstein tensor then implies a constraint on the metric perturbation of the form
\be
\label{Bianchi0}
\nabla_\mu \left(F k^\mu k^\nu \right) = 0 \, .
\ee
Let us define $h_{\mu\nu} \equiv F k_\mu k_\nu$.  Then, generically, 
\be
\nabla_\mu h^{\mu\nu}=\bnabla_\mu h^{\mu\nu}   +\Delta\Gamma^\mu{}_{\mu\rho}h^{\rho\nu} +\Delta\Gamma^\nu{}_{\mu\rho}h^{\mu\rho} \, ,
\ee
where quantities defined with respect to the reference metric $f_{\mu\nu}$ will be denoted with a bar, to distinguish them from quantities defined with respect to the dynamical metric $g_{\mu\nu}$.  The difference between the two connections is given by
\be
\label{eq:KS-connection-difference}
    \Delta\Gamma^\nu{}_{\mu\rho}
    =\frac12g^{\nu\sigma}
    \left(\bnabla_\mu h_{\sigma\rho}
    +\bnabla_\rho h_{\sigma\mu}
    -\bnabla_\sigma h_{\mu\rho}\right) \, .
\ee
Using Jacobi's formula for the derivative of a determinant, we can write
\be
\Delta\Gamma^\rho{}_{\rho\mu}=\partial_\mu\log\sqrt{\frac{|\det g|}{|\det f|}} =0\, ,
\ee
where we have invoked $\det g =\det f.$  Moreover, 
\be
\Delta\Gamma^\nu{}_{\mu\rho}k^\mu k^\rho=0 \, ,
\ee
as $ k^\rho \bnabla_\mu k_\rho =\frac{1}{2}\bnabla_\mu(k^\rho k_\rho)=0$.  We thus have
\be
\nabla_\mu h^{\mu\nu} = \bnabla_\mu h^{\mu\nu}.
\ee
I.e., the Bianchi constraint \eqref{Bianchi0} holds with respect to both the dynamical and the reference metrics.  It follows that
\be
\label{divergence}
\bar{\nabla}_\mu \left(F k^\mu k^\nu \right) = \bar{\nabla}_\mu \left(F k^\mu\right) k^\nu + F k^\mu  \bar{\nabla}_\mu k^\nu = 0 \, .
\ee
For this equation to hold, it is either the case that each term vanishes separately or that
\be
k^\mu  \bar{\nabla}_\mu k^\nu \propto k^\nu \, .
\ee
In other words, the Bianchi constraint enforces that $k^\mu$ is geodesic, albeit in a potentially non-affine parametrization. We can choose an affine parameter by rescaling 
\be
k\mapsto\lambda\, k\, ,~~~~ F \mapsto F/\lambda^2 \, ,
\ee
leaving $F k_\mu k_\nu$ unchanged while setting $k^\mu\bnabla_\mu k^\nu=0$. 

For affine parametrization, the Bianchi constraint \eqref{divergence} becomes
\be
\label{Bianchi}
k^\mu \bar{\nabla}_\mu F +F\, \bar{\nabla}_\mu k^\mu = 0\, .
\ee 
We note that the requirement of geodesicity also follows for any stress tensor that satisfies $T_{\mu\nu} k^\mu k^\nu =0$ \cite{StephaniKramer2003} and is not specific to the massive gravity term in the equations of motion.  However, the Bianchi constraint \eqref{Bianchi} is specific to massive gravity, precisely in that it constrains the form of the metric rather than the stress tensor.  The imposition of this constraint is central to our results in section \ref{sec:Petrov} and would not follow for General Relativity coupled to a null fluid.

\section{Flat Spacetime No-go's}
 \vspace{-.5cm}
We now restrict our attention to the case of a flat reference metric $f_{\mu\nu} = \eta_{\mu\nu}$.   Accordingly, we replace the background covariant derivative with partial derivatives $\bar{\nabla}_\mu \rightarrow \partial_\mu$ everywhere appropriate.  For a flat $f_{\mu\nu}$, the Ricci scalar of $g_{\mu\nu}$ is given by
\be
\label{R0}
R = \partial_{\mu} \partial_{\nu} (F k^\mu k^\nu) = 0 \, ,
\ee
which vanishes due to the Bianchi constraint. The Ricci tensor is given by 
\be
\label{RicciTensor}
R^\mu_{~\nu} = -\frac{1}{2} \partial^2 \!\left(F k^\mu k_\nu\right) \, ,
\ee
so that the non-perturbative equations of motion \eqref{EOM} become
\be
\left(\partial^2-m^2\right)\left(F k^\mu k_\nu\right) = -16 \pi G T^\mu_{~\nu} \, .
\ee
We see that the trace of the stress-energy tensor must vanish $T=0$ in order for the equations of motion to be consistent.  In other words, Kerr-Schild solutions in massive gravity only hold for a traceless source and are inapplicable to, e.g., black hole solutions with 
\be
\label{TBH}
T^{\mu\nu} = M \delta^\mu_0 \delta^\nu_0 \delta^3(\vec{x}) \, .
\ee

We can compare this situation to the case of generic (i.e., not Kerr-Schild) linearized massive gravity around a flat background (see, e.g., \cite{Hinterbichler:2011tt}) for which the Bianchi constraint implies
\be
\partial_\mu h^{\mu\nu} - \partial^\nu h =0 \, .
\ee
and the equations of motion are given by
\be
\left(\partial^2-m^2\right)h_{\mu\nu} = -16 \pi G \left[T_{\mu\nu}-\frac{1}{3}\left(\eta_{\mu\nu}-\frac{\partial_\mu\partial_\nu}{m^2} \right)T \right] \, . 
\ee
For generic linearized gravity, where the trace of the metric perturbation is non-vanishing, there is no issue with a delta-function source.  

We can understand this difference in the following way.  Massive gravity has no diffeomorphism invariance: the symmetry is broken by the mass term which couples the dynamical metric to the fixed reference metric.  The Bianchi constraint can be thought of as a manifestation of the broken diffeomorphism invariance of massive gravity.  It effectively enforces the correct ``gauge" of massive gravity.  Picking the Kerr-Schild form for the metric is like making an additional gauge choice which is not guaranteed to agree with the fixed gauge of massive gravity.  Thus we see that only certain sources in massive gravity are compatible with the choice of Kerr-Schild form.

\section{Optical Constraints}
\label{sec:Optical}
 \vspace{-.5cm}
We now consider additional constraints on the behavior of the null rays $k^\mu$ coming from the massive gravity equations of motion in the vacuum, i.e., away from a source.  To do so, we adopt the Newman-Penrose formalism, following the usual conventions (see, e.g., \cite{StephaniKramer2003}).  We define the complex null tetrad
\be
\{e_a^\mu\} = \left(m^\mu,\bar{m}^\mu, \ell^\mu,n^\mu\right) \, .
\ee
The only non-zero inner products among the null vectors are given by $\ell^\mu n_\mu = -1$ and $m^\mu \bar{m}_\mu = 1$.  A generic metric can be written as
\be
\label{metric}
g_{\mu\nu} = -2\,\ell_{\left(\mu\right.} n_{\left.\nu\right)}+2 \,m_{\left(\mu\right.} \bar{m}_{\left.\nu\right)} \, .
\ee
For the Kerr-Schild metric in particular, we can identify $k^\mu = \ell^\mu$.

Following reference \cite{Ortaggio:2008iq}, we consider the optical tensor which encodes the shear, expansion and twist of null rays.  If we follow a small bundle of neighboring rays, their transverse separation changes according to how the tangent vector $k^\mu$ varies across the bundle. We describe this variation by projecting $\partial_\mu k_\nu$ onto the screen spanned by two orthonormal, spacelike vectors
\be
e_1^{~\mu} = \frac{m^\mu+\bar{m}^\mu}{\sqrt{2}}\, , ~~~~e_2^{~\mu} = \frac{m^\mu-\bar{m}^\mu}{i\sqrt{2}}\, .
\ee
The optical tensor is then given by
\be
\label{optical_tensor}
L_{ij} = e_i^{~\mu}e_j^{~\nu}\partial_\nu k_\mu \, , ~~~~i,j \in \{1,2\}.
\ee
This can be decomposed as
\be
\label{lij}
L_{ij}= \frac{1}{2}\theta \delta_{ij}+\sigma_{ij}+\omega_{ij}\, ,
\ee
where $\theta = {\rm tr} L$ is the expansion, $\sigma_{ij} = L_{(ij)} - \tfrac{1}{2}\theta \delta_{ij}$ is the shear and $\omega_{ij} = L_{[ij]}$ is the twist.  Considering a small circular cross section of the bundle, expansion enlarges or shrinks
this circle uniformly, whereas shear stretches it along one direction and compresses it along the other, producing an ellipse without changing the area to first order. Twist is the local rotation of the separation vectors within the screen.

We continue to assume that $f_{\mu\nu} = \eta_{\mu\nu}$ so that, in particular, $R=0$ via equation \eqref{R0}.  Starting from the vacuum equations of motion for a flat reference metric,
\be
R_{\mu\nu} +\frac{1}{2}m^2 F(x) k_\mu k_\nu = 0 \, ,
\label{vacuum_eom}
\ee
we see that the screen projection of the Ricci tensor vanishes
\be
\label{eeR}
e_i^{~\mu} e_j^{~\nu} R_{\mu\nu} = 0\, , ~~~~i,j \in \{1,2\}\,.
\ee
Using the form of the Ricci tensor \eqref{RicciTensor}, and imposing both geodesicity and the Bianchi constraint \eqref{Bianchi}, equation \eqref{eeR} becomes
\be
g^{\lambda \kappa}(e_i^{~\mu}\partial_\lambda k_\mu)(e_j^{~\nu}\partial_\kappa k_\nu)=0\, , ~~~~i,j \in \{1,2\}\, .
\ee
Writing the metric $g^{\lambda\kappa}$ above using the Newman-Penrose form \eqref{metric} and invoking the geodesicity of $\ell^\mu = k^\mu$, this becomes a constraint on the optical tensor \eqref{optical_tensor}
\be
\sum_l L_{il}L_{jl} =0 \,  , ~~~~i,j,l \in \{1,2\}.
\ee
Because the sum is over a Euclidean metric, it means that every entry of the $2\times 2$ matrix is vanishing
\be
\label{eq:L0}
L_{ij}  =0 \, .
\ee
The vanishing of $L_{ij}$ means that the expansion, shear and twist must all vanish independently.  This is the defining property of a Kundt congruence.  Thus we see that, in the vacuum, Kerr-Schild massive gravity solutions must be of the Kundt type.  We emphasize that this result is specific to massive gravity as opposed to General Relativity coupled to a null fluid $T_{\mu\nu} = \rho k_\mu k_\nu$ where the geodesic null vector $k^\mu$ need not be shear-free \cite{StephaniKramer2003}.

\section{Petrov Classifications}
\label{sec:Petrov}
 \vspace{-.5cm}
We now consider the Petrov classification of allowed Kerr-Schild solutions in massive gravity in the vacuum, which tells us the algebraic structure of the Weyl curvature tensor.  (See, e.g., \cite{StephaniKramer2003}.) In the Newman-Penrose formulation, the Weyl tensor is encoded by five complex scalars $\Psi_i$ which allow us to determine that algebraic structure \cite{NewmanPenrose1962,PenroseRindler1984}. 
\be
\label{Wscalars}
\begin{array}{ccl}
\Psi_0 & = & C_{\mu\nu\rho\sigma}\,\ell^\mu m^\nu\ell^\rho m^\sigma \\
\Psi_1 & = & C_{\mu\nu\rho\sigma}\,\ell^\mu n^\nu\ell^\rho m^\sigma \\
\Psi_2 & = & C_{\mu\nu\rho\sigma}\,\ell^\mu m^\nu\bar m^\rho n^\sigma \\
\Psi_3 & = & C_{\mu\nu\rho\sigma}\,\ell^\mu n^\nu\bar m^\rho n^\sigma \\
\Psi_4 & = & C_{\mu\nu\rho\sigma}\,n^\mu\bar m^\nu n^\rho\bar m^\sigma \, .
\end{array}
\ee 
A null direction $\ell$ is principal when $\Psi_0=0$, and repeated when also $\Psi_1=0$. The multiplicities of the four principal directions determine the Petrov class, as summarized in table~\ref{tab:petrov_pnd}; type~$O$ is the exceptional case in which the Weyl tensor vanishes.

It is known that, in vacuum General Relativity, Kerr-Schild spacetimes of the Kundt type must be Petrov type $N$ \cite{StephaniKramer2003,Ortaggio:2008iq}.  We cannot invoke that result directly here since the mass term of massive gravity violates the ``vacuum" assumption of General Relativity.  In particular, we have $R_{\mu\nu} = -\frac{1}{2}m^2 F(x) k_\mu k_\nu$ rather than $R_{\mu\nu}=0$.  However, it turns out that we can still show that in vacuum massive gravity, solutions must be type $N$.

To do so, we note that \eqref{eq:L0} implies that
\be
\theta = \partial_\mu k^\mu = 0 \, ,
\ee
and thus, from the Bianchi constraint \eqref{Bianchi}, that
\be
k^\mu \partial_\mu F = 0 \, .
\ee
We now consider the Riemann tensor with these constraints.  Using the explicit expressions for the curvature for geodesic Kerr--Schild metrics on a flat background~\cite[App.~A, eqs.~(A1)-(A6)]{Ortaggio:2008iq} , we find
\be
k^\mu R_{\mu\nu\alpha\beta} = 0\, .
\ee
Since $R=0$, the four-dimensional Weyl tensor is
\be
    C_{\mu\nu\rho\sigma} = R_{\mu\nu\rho\sigma} - 2\, g_{[\mu|[\rho}R_{\sigma]|\nu]} \, .
\ee
Using \eqref{vacuum_eom}, it follows that
\be
k^\mu C_{\mu\nu\alpha\beta} = 0\, ,
\ee
for the Weyl tensor.  Comparing with \eqref{Wscalars}, this means that the only possible non-zero Weyl scalar is $\Psi_4$.  This indicates a Petrov classification of $N$ if $\Psi_4 \neq 0$ and $O$ otherwise.  Type $D$ solutions would require $\Psi_2 \neq 0$. 

\begin{table}[t!]
\centering
\begin{tabular}{c c c c}
\hline
~Type~ & ~Multiplicity~ & ~Nonzero Scalars~ & ~Directions~ \\
\hline
I & $(1,1,1,1)$ & Generic & \TypeIIcon \\[0.6ex]
II & $(2,1,1)$ & $\Psi_2,\ \Psi_4$ & \TypeIIIcon \\[0.6ex]
D & $(2,2)$ & $\Psi_2$ & \TypeDIcon \\[0.6ex]
III & $(3,1)$ & $\Psi_3$ & \TypeIIIIcon \\[0.6ex]
N & $(4)$ & $\Psi_4$ & \TypeNIcon \\[0.6ex]
O & --- & None & \TypeOIcon \\[0.6ex]
\hline
\end{tabular}
\caption{Petrov classes by principal-null-direction multiplicity \cite{StephaniKramer2003}. 
Parallel arrows represent coincident directions.}
\label{tab:petrov_pnd}
\end{table}

Let us consider type $O$, for which $C_{\alpha \beta \mu \nu} = 0$.  We note that the usual Bianchi identity applied to the Weyl tensor gives
\be
\nabla^\alpha C_{\alpha \beta \mu \nu} = \frac{1}{2}\left(\nabla_\mu R_{\beta\nu}-\nabla_\nu R_{\beta\mu} \right) = 0\, .
\ee
Using \eqref{vacuum_eom}, it follows that $\nabla_\mu h_{\beta\nu}=\nabla_\nu h_{\beta\mu}$ and using $ \Gamma^{\lambda}{}_{\mu\beta} k_\lambda = 0$, it follows that $\partial_\mu h_{\beta\nu}=\partial_\nu h_{\beta\mu}$. Contracting with $\partial^\mu$ and applying the Bianchi constraint once more yields $\partial^2  h_{\beta\nu} = m^2 h_{\beta\nu} =0 $. Thus we see that Type $O$ solutions are restricted to pure Minkowski spacetime.  We conclude that the only non-trivial Kerr-Schild vacuum solutions in massive gravity must be type $N$.

\section{Solutions}
\label{sec:solutions}
 \vspace{-.5cm}
As an illustration, we consider pp-waves. These are a subclass of Kundt spacetimes with the more stringent condition
\be
\partial_\mu k_\nu = 0 \, , 
\ee
in contrast to the Kundt spacetime condition \eqref{eq:L0}.  As mentioned above, pp-wave solutions in massive gravity have already been found in the literature.  Generically, the metric takes the form
\be
ds^2 = - du dv + F(u, \vec{x})du^2 + d\vec{x}^2 \, . 
\ee
The equations of motion become, simply,
\be
(\partial_i \partial^i-m^2)F(u, \vec{x})=-16 \pi G T_{uu} \, ,
\label{eom_simplified}
\ee
where the $i=1,2$ index runs over the transverse plane coordinates $\vec{x}$.

Shockwave solutions can be written as \cite{Camanho:2016opx,Hinterbichler:2017qyt}
\be
F(u, \vec{x}) = \frac{p}{\pi M_P^2} A(u)\,K_0(m |\vec{x}|) \, ,
\ee
for the source
\be
T_{\mu\nu} = p\, A(u)\delta^2(\vec{x}) k_\mu k_\nu \, .
\ee
There also exist vacuum solutions of the form
\be
F(u, x, y) = A_x(u) {\rm e}^{mx} + A_y(u) {\rm e}^{my} \, ,
\ee
in analogy with known pp-wave solutions in topologically massive gravity \cite{Chow:2009km}.

More broadly, vacuum solutions that are regular at the origin can be expressed in polar coordinates in terms of modified Bessel functions of the first kind.  In particular, the solution
\be
\label{Bessel}
F(u,b,\phi) \sim {\rm Re} \left[ A(u){\rm e}^{i n \phi} \right] I_n(m b) \, ,
\ee
for $n=2$ recovers the known gravitational wave solutions for General Relativity in the massless limit \cite{Harte:2016vwo}
\be
F(u,x,y) \sim A_+(u)\, (x^2-y^2)+A_\times(u)\,  2xy \, .
\ee
However, we caution that these solutions \eqref{Bessel} should not be strictly interpreted as gravitational waves in massive gravity, which must obey a massive dispersion relation.

\section{Generalizing to Bigravity}
 \vspace{-.5cm}
One could ask whether extending the above discussion to the case of bigravity \cite{Hassan:2011zd} might allow for a greater range of Kerr-Schild type solutions.  In bigravity, the reference metric $f_{\mu\nu}$ is promoted to a dynamical metric with its own Einstein Hilbert term in the action.  This restores diffeomorphism invariance and yields a theory of one massless spin-2 particle interacting with one massive spin-2 particle.  The Lagrangian is given by
\begin{align}
\label{big}
{\cal L} = &\frac{M_g^2}{2}\sqrt{-g}R[g]+\frac{M_f^2}{2}\sqrt{-f}R[f]\\ \nonumber
&-m^2M_*^2 \sqrt{-g}\sum_{n=0}^4 \beta_n S_n(\sqrt{g^{-1} f})  \, ,
\end{align}
where 
\be
M_* \equiv \left(\frac{1}{M_g^2}+\frac{1}{M_f^2}\right)^{-1/2}\, .
\ee
In particular, we could consider a Kerr-Schild ansatz of the form
\be
\begin{aligned}
g_{\mu\nu} &= \eta_{\mu\nu} +G(x) k_\mu k_\nu \, ,\\
f_{\mu\nu} &= \eta_{\mu\nu} +F(x) k_\mu k_\nu \,  ,
\end{aligned}
\ee
which still linearizes the equations of motion and trivializes the matrix square root.  The bigravity equations of motion become
\be
\label{bigeom}
\begin{aligned}
M_g^2\, \hat{\cal O}^{\alpha\beta}_{~~\mu\nu}(G(x)k_\alpha k_\beta)+\frac{m^2 M_*^2}{2}\left(G(x)-F(x)\right)k_\mu k_\nu = T^{(g)}_{\mu\nu}\, , \\
M_f^2\, \hat{\cal O}^{\alpha\beta}_{~~\mu\nu}(F(x)k_\alpha k_\beta)+\frac{m^2 M_*^2}{2}\left(F(x)-G(x)\right)k_\mu k_\nu = T^{(f)}_{\mu\nu}\, ,
\end{aligned}
\ee
where $\hat{\cal O}^{\alpha\beta}_{~~\mu\nu}h_{\alpha\beta}$ is short hand for the linearized Einstein tensor.

Unfortunately, precisely because the nature of the Kerr-Schild ansatz is to linearize the equations of motion, the bigravity equations of motion can be expressed as two decoupled equations for the mass eigenstates: one for a massless spin-2 particle and one for a massive spin-2 particle.  In particular, we can define two functions $H_0(x)$ and $H_m(x)$ such that
\be
\begin{aligned}
G(x) = H_0(x) + \frac{M_*^2}{M_g^2} H_m(x) \, , \\
F(x) = H_0(x) - \frac{M_*^2}{M_f^2} H_m(x) \, .
\end{aligned}
\ee
From \eqref{bigeom}, we then get one equation of motion for the massless mode $h^{(0)}_{\mu\nu} \equiv H_0(x)k_\mu k_\nu$,
\be
\hat{\cal O}^{\alpha\beta}_{~~\mu\nu} h^{(0)}_{\alpha\beta} = \frac{1}{M_g^2+M_f^2}(T^{(g)}_{\mu\nu}+T^{(f)}_{\mu\nu})\, ,
\ee
and a second decoupled equation for the massive mode $h^{(m)}_{\mu\nu} \equiv H_m(x)k_\mu k_\nu$,
\be
\hat{\cal O}^{\alpha\beta}_{~~\mu\nu}h^{(m)}_{\alpha\beta}+\frac{m^2}{2}h^{(m)}_{\mu\nu} = \frac{1}{M_g^2}T^{(g)}_{\mu\nu}-\frac{1}{M_f^2}T^{(f)}_{\mu\nu}\, .
\ee
The first equation is just the usual equation of motion for General Relativity with a Kerr-Schild ansatz while the second equation must obey precisely the analysis for Kerr-Schild solutions in massive gravity presented here.  We refer to section 4.3 of reference \cite{Bonifacio:2017nnt} where this is worked out explicitly for the bigravity shockwave.

\section{Discussion}
\label{discuss}
\vspace{-.5cm}
The Kerr-Schild form turns out to be a highly restrictive ansatz in massive gravity and bigravity, eliminating all non-trivial solutions except those of Petrov type $N$.  One could ask whether relaxing any of the additional assumptions of this work could change this outcome.  In this work, we assumed a flat reference metric so that (1) the equations of motion have a well-defined weak field limit around flat spacetime and (2) all non-trivial physics is captured by the Kerr-Schild term rather than by the background.  However, interesting solutions might still exist away from a flat reference metric.

We could also consider a non-zero stress-energy tensor.  If we are interested in black hole solutions, this might be broadly motivated by considering a black hole with a charge or with some scalar hair.  Indeed, running the same analysis as above away from the vacuum shows that transverse components of the stress-energy tensor $T_{ij}$ can support non-Kundt congruences with non-vanishing expansion, shear, or twist.  With $T_{\mu\nu}$ conserved, the transverse components of the field equations give $8 \pi G T_{ij}=-F(LL^T)_{ij}$ and $\Psi_2=-\frac{F}{4}\left(\theta-i\omega_{ij}\epsilon^{ij}\right)^2$ (see \eqref{lij}), so type-II and type-$D$ spacetimes are no longer excluded.  However, we note that this alone cannot avoid the issue of needing a trace-free source: adding additional fields outside a delta function source for a black hole will not render the stress tensor trace-free.

\bigskip
\noindent {\bf Acknowledgements}: 
We would like to thank Leo Stein for discussions a long time ago. RAR is supported by the US Department of Energy Grant No. DE-SC0010118. LFS is supported by the Carnegie Mellon University Presidential Fellowship, sponsored by Tata Consultancy Services (TCS). Claude 5.2 Fable and GPT 6.2 Astra were useful for discussions, literature searches, and proof checks.

\bibliographystyle{apsrev4-1}
\bibliography{KerrSchild}

\end{document}